\documentclass[
aps,
prl,
reprint,
showkeys,
twocolumn,
superscriptaddress
]{revtex4-2}

\usepackage{natbib}
\usepackage{tabularx}
\usepackage{breqn}
\usepackage{textgreek}
\usepackage{subscript}
\usepackage{natbib}

\usepackage{color}
\usepackage{amsfonts}
\usepackage{textcomp}
\usepackage{amsmath}
\usepackage{easyReview}
\usepackage{upgreek}
\usepackage{subfigure}
\usepackage{booktabs}

\definecolor{link}{RGB}{57,106,177}
\definecolor{darkgreen}{RGB}{0,128,0}
\definecolor{blue}{RGB}{0,0,0}
\usepackage{graphicx}

\begin{document}

\title{A novel photon-counting-based “quantumness” quantifier for multimode optical fields}

\author{Ivo Pietro Degiovanni}
\email{i.degiovanni@inrim.it}
\affiliation{Istituto Nazionale di Ricerca Metrologica
(INRIM) - Torino 10135 - Italy}









\begin{abstract}
\noindent
 We introduce $d^{(k)}$, a novel photon count-based “quantumness” quantifier for optical-fields. Like the Glauber autocorrelation functions $g^{(k) } (0)$, $d^{(k)}$ is independent of the overall optical losses. It is also insensitive to Poissonian noise and can be more readily decomposed into contributions from individual optical modes. Through examples in photon-statistics-based super-resolution microscopy and the characterisation of photon sources, we show that $d^{(k)}$ offer substantial advantages with respect to $g^{(k) } (0)$.   
\end{abstract}

\maketitle


With the rapid rise of quantum technologies, the rigorous quantification of  quantum resources has become increasingly important \cite{Chitambar2019}.
Well-defined quantumness quantifiers help identify quantum resources and clarify which tasks or advantages those resources can support \cite{Chitambar2019}, so that comparisons between quantum states, protocols, and platforms are meaningful.
Examples include measures of entanglement and coherence, which characterise resources central to quantum information processing \cite{Horodecki2009, Baumgratz2014}.
In quantum metrology, quantum Fisher information links the properties of quantum states with attainable measurement precision, illustrating the practical value of carefully chosen quantifiers \cite{Paris2009, Pezze2018}. 
Because quantumness quantifiers capture different features and can rank states differently, the choice should reflect the physical question or resource of interest \cite{Miranowicz2015, Shchukin2005}. 

Photon-counting statistics provide a direct way to characterise nonclassical light by comparing photon-count fluctuations with Poissonian statistics \cite{Mandel1979}. 
Two common quantifiers are the Fano factor $f=Var(n)/\langle n \rangle$ and the Mandel parameter $Q=(Var(n)-\langle n \rangle)/\langle n\rangle$, related by $Q=f-1$.
For Poissonian light $f=1$ ($Q=0$), while $f<1$ ($Q<0$) corresponds to sub-Poissonian statistics, a well-established signature of nonclassical light \cite{Mandel1979}. 
These second-order measures are informative but do not capture every quantum feature: squeezing need not coincide with sub-Poissonian statistics, and higher-order photon-number factorial moments provide additional nonclassicality criteria \cite{Mandel1982}.

The estimated values $f$ and $Q$ are generally modified by the presence of optical losses and detection inefficiencies. When one wants to estimate the emission properties of a source removing the optical loss-induced modification, one should carefully estimate these optical losses and properly correct the values of these quantifiers. Otherwise, one can use a photon-number-related non classicality parameter such as the Glauber autocorrelation functions \cite{Glauber1963,MandelWolf1995, Stevens2014, Migdall2013}, which are insensitive to this kind of losses. 

In quantum optics, Glauber autocorrelation functions $g^{(k)}$ describe how the electric fields are correlated at different spatio-temporal positions. For example, the second-order autocorrelation $g^{(2)}(\tau)$ describes the autocorrelation of the field at two times separated by a time interval $\tau$ revealing whether photons tend to arrive together (bunching) or separately (antibunching). At zero delay, $g^{(k)}(0)$, the autocorrelation function describes the statistics of the light emitted, it is given by the factorial moments of the photon number operator $\hat{n}$, e.g., $g^{(2)}(0)=\langle \hat{n} (\hat{n} -1)\rangle / \langle \hat{n}\rangle^2$: ideal coherent light has $g^{(2)}(0)=1$; single-mode thermal light has $g^{(2)}(0)=2$; and an ideal single-photon source has $g^{(2)}(0)=0$ \cite{MandelWolf1995, Migdall2013}. 

Higher orders $g^{(k)}(0)$ with $k>2$ can reveal features that $g^{(2)}(0)$ misses and help distinguish nonclassical or non-Gaussian light from classical mixtures. Researchers have already exploited higher orders $g^{(k)}(0)$ for several applications such as, e.g., characterisation of faint quantum states and photon sources \cite{Laiho2022,Stevens2010, Ma2011, Dynes2018}; investigation on coupled emitters and light–matter interactions showing multi-emission processes and interaction effects that are hard to separate using $g^{(2)}$ only \cite{amgar2019, Rundquist2014}; investigation of interference between two squeezed vacuum states \cite{Azizi2025}; super-resolution microscopy with single-photon emitters \cite{Schwartz2013, GattoMonticone2014, Israel2017, Tenne2019}. Higher order moments (and cumulants) are also used in several other practical scenarios ranging from superresolution as in the case of the cumulants used for the SOFI technique \cite{Dertinger2009}, to the identification on non-Gaussian states and correlated clusters \cite{Chalopin2026} also for describing phase transitions \cite{Allemand2026}. 

In this paper, we introduce a novel photon count-based “quantumness” quantifier dubbed $d^{(k)}$, being $k$ the quantifier order. Analogously to Glauber autocorrelation functions $g^{(k) } (0)$, we will show that $d^{(k)}$ are independent of overall optical losses (including photon detection efficiency), making it particularly suitable for scenarios where detection channel calibration is, for some reason, challenging. For multimode optical fields $d^{(k)}$ admit a much simpler decomposition in terms of contributions from the individual optical modes with respect to $g^{(k) } (0)$, thus providing a more direct access to the modal structure of the emitted light. Furthermore, some existing or forthcoming $d^{(k)}$ applications will be presented in the following.


\textit{$d^{(k)}$: a novel quantumness quantifier.}
The zero delay Glauber autocorrelation function at the $k$-th order is defined in therm of the factorial moments of the photon number operator as $g^{(k)}(0)=\langle \hat{n} (\hat{n} -1) ...(\hat{n} -k+1) \rangle / \langle \hat{n}\rangle^{k}$, with $\hat{n} = \sum_{n=0}^{\infty} n | n \rangle \langle n | $. 

An efficient way to obtain the factorial moments of the photon number operator takes advantage of the quantum factorial moment generating function
\begin{equation} \label{Mgen}
    \mathcal{M}(t)= Tr [ \hat{\rho} t^{\hat{n}} ]=\sum_{n=0}^{\infty} t^{n} P(n) ,
\end{equation}
 where $ P(n)=\langle n| \hat{\rho} | n \rangle$. The factorial moments can be calculated as  
\begin{equation} \label{defMom}
   M^{(k)}= \langle \hat{n} (\hat{n} -1) ...(\hat{n} -k+1) \rangle =\frac{d^{k} \mathcal{M}(t)  }{d t^{k}} |_{t=1} .
\end{equation}

The novel quantumness quantifier $d^{(k)}$ is somehow analogous to the $g^{(k)}(0) $, the difference is that it is defined in terms of the factorial cumulants rather than of the factorial moments of the photon number distribution. Specifically, the quantum factorial cumulant generating function is
\begin{equation} \label{FCgen}
\mathcal{F}(t)= \log \{ Tr [ \hat{\rho} t^{\hat{n}} ] \}= \log[\mathcal{M}(t) ], 
\end{equation}   
and the factorial cumulants are obtained as
\begin{equation} \label{defMom}
F^{(k)}= \frac{d^{k} \mathcal{F}(t)  }{d t^{k}} |_{t=1} .
\end{equation}

Thus, the quantumness quantifier $d^{(k)}$ is
\begin{equation}   \label{dk}
d^{(k)}= \frac{F^{(k)} }{(F^{(1)})^{k}}=\frac{F^{(k)} }{ \langle \hat{n} \rangle^{k} },
\end{equation}
noting that $F^{(1)}=M^{(1)}=\langle \hat{n} \rangle$.

In Table 1 $g^{(k)}(0)$ and $d^{(k)}$ values are presented for some examples of photon number probability distributions, namely: the Poissonian source with mean number of photons $\mu$ (i.e. $P_{poi}(n)=\frac{\mu^{n} e^{-\mu}}{n!}$) \cite{MandelWolf1995, ScullyZubairy1997}; the multi-thermal source with $\mathcal{N}$ modes equally populated with each mode having mean number of photons $\mu$ (i.e. $P_{mth}(n)=\frac{(n+\mathcal{N}-1)!}{n! (\mathcal{N}-1)!} (1+\mu)^{-\mathcal{N}}(\frac{\mu}{1+\mu})^{n}$) \cite{Mandel1959, MandelWolf1995}; the $N$-photon Fock state source (i.e. $P_{N-Fock}(n)=\delta_{n,N}$, $\delta$ being the Kronecker's delta) \cite{MandelWolf1995, ScullyZubairy1997}. We underline that in the case of the traditional bound between the quantum and the classical world - the Poissonian distribution - the value moves from 1 in the case of $g^{(k)}(0)$ to 0 in the case of $d^{(k)}$; this has some practical advantage, as we will see in the following. In the case of the $N$-photon Fock state source, it is interesting to note that only the even orders of $d^{(k)}$ are negative, while the odd orders are positive. In End Matters we discuss the relations between $d^{(k)}$ and $g^{(k)}(0)$.

\begin{table}[ht] \label{Table1}
\centering
\begin{tabular}{|c|c|c|c|}
\hline
  & Poisson & Multi-thermal ($\mathcal{N}$-modes)  & N-photon (Fock) \\ \hline\hline
$g^{(2)}(0)$ & 1 & $\frac{\mathcal{N}+1}{\mathcal{N}}$ & $\frac{N-1}{N}$ \\ \hline
$d^{(2)}$ & 0 & $\frac{1}{\mathcal{N}}$ & $ - \frac{1}{N}$ \\ \hline\hline
$g^{(3)}(0)$ & 1 & $\frac{(\mathcal{N}+1)(\mathcal{N}+2)}{\mathcal{N}^{2}}$ & $\frac{(N-1)(N-2)}{N^{2}}$ \\ \hline
$d^{(3)}$ & 0 & $\frac{2}{\mathcal{N}^{2}}$ &  $  \frac{2}{N^{2}}$ \\ \hline\hline
$g^{(4)}(0)$ & 1 & $\frac{(\mathcal{N}+1)(\mathcal{N}+2)(\mathcal{N}+3)}{\mathcal{N}^{3}}$ & $\frac{(N-1)(N-2)(N-3)}{N^{3}}$ \\ \hline
$d^{(4)}$ & 0 & $\frac{6}{\mathcal{N}^{3}}$ & $- \frac{6}{N^{3}}$ \\ \hline
\end{tabular}
\caption{$g^{(k)}(0)$ and $d^{(k)}$ values for Poissonian, multi-thermal (with $\mathcal{N}$ modes equally populated), and $N$-photon Fock state photon number probability distributions. }
\end{table}

\textit{Optical losses and non-unit detection efficiency.}  Glauber autocorrelation functions are particularly appealing in an experimental scenario, because of their well known insensitivity to optical losses and non-unit detection efficiency \cite{MandelWolf1995, Migdall2013}.  
The completely positive trace preserving map corresponding to optical losses - summarised in the transmissivity parameter $\eta$ accounting also for non-unit detection efficiency - can be expressed in terms of Krause operators in the photon number bases as \cite{Chuang1997, nielsen2010} $K_{j}^{(\eta)}=
\sum_{n=j}^{\infty}
\sqrt{\binom{n}{n-j}}\,
\eta^{(n-j)/2}
(1-\eta)^{j/2}
\lvert n-j\rangle\langle n\rvert.$
Thus, the output state in the presence of optical losses can be expressed as  $\hat{\rho}_{\eta}=\sum_{j} K_{j}^{(\eta)} \hat{\rho} K_{j}^{(\eta) \dagger}$.

An unconventional but useful way (specifically for the subsequent discussion related to $d^{(k)}$) to show the insensitivity of the zero-delay Glauber autocorrelation functions to the optical losses exploits the quantum factorial moment generating function in Eq. (\ref{Mgen}): $\mathcal{M}_{\eta}(t)=Tr[\hat{\rho}_{\eta } t^{\hat{n}}]= \sum_{m=0}^{\infty} t^{m} P_{\eta}(m)$, with $P_{\eta}(m)= \sum_{n=m}^{\infty}
 \binom{n}{m}
\eta^{m}
(1-\eta)^{n-m} \langle n| \hat{\rho} | n \rangle $. $ \mathcal{M}_{\eta}(t)$ can be expressed in terms of the quantum factorial moment generating function of $\hat{\rho}$ as
\begin{equation} \label{Mgeneta}
    \mathcal{M}_{\eta}(t)= \mathcal{M}(1-\eta+\eta t),
\end{equation}
and, exploiting Fa{\`a} di Bruno's formula \cite{Comtet1974, Johnson2002}, we obtain the useful relation for the photon counting factorial moments in the presence of optical losses: 
\begin{equation} \label{defMom}
   M_{\eta}^{(k)}= \frac{d^{k} \mathcal{M}(1-\eta+\eta t)  }{d t^{k}} |_{t=1} = \eta^{k} M^{(k)},
\end{equation}
demonstrating that $g^{(k)}(0)=\frac{ M_{\eta}^{(k)}}{( M_{\eta}^{(1)})^{k}}= \frac{ M^{(k)}}{( M^{(1)})^{k}}$ is not affected by the presence of optical losses.

The same argument holds for the novel quantifier $d^{(k)}$. Given the relation between the quantum factorial cumulant generating function and the quantum factorial moment generating function in Eq. (\ref{FCgen}), it is obvious that $\mathcal{F}_{\eta}(t)= \mathcal{F}(1-\eta+\eta t).$ Taking advantage, once again, of the Fa{\`a} di Bruno's formula, with a little algebra, one can prove that also in the case of the factorial cumulants $F_{\eta}^{(k)}= \frac{d^{k} \mathcal{F}(1-\eta+\eta t)  }{d t^{k}} |_{t=1} = \eta^{k} F^{(k)}$, showing that $d^{(k)}$ values are not affected by optical losses exactly as $g^{(k)}$.  

\textit{Multi-mode optical field.} The real advantage of $d^{(k)}$ versus $g^{(k)}(0)$ emerges in the presence of multi-mode optical fields $\rho=\bigotimes_{\alpha } \rho_{\alpha}$, $\rho_{\alpha}$ being the density matrix of the $\alpha$-th single mode optical field. To calculate $g^{(k)}(0)$ and $d^{(k)}$ we need to consider the factorial moments and the factorial cumulants of the operator total number of photons $\hat{N}=\sum_{\alpha} \hat{n}_{\alpha}$ ($\hat{n}_{\alpha} = \sum_{n_{\alpha}=0}^{\infty} n_{\alpha} | n_{\alpha} \rangle \langle n_{\alpha} | $ the photon number operator of the mode $\alpha$). The quantum factorial moment generating function is  
\begin{equation} \label{MGmm}
  \mathcal{M}(t)= Tr [ \hat{\rho} t^{\hat{N}} ]=\Pi_{\alpha}  Tr_{\alpha} [ \hat{\rho}_{\alpha} t^{\hat{n}_{\alpha}} ]= \Pi_{\alpha} \mathcal{M}_{\alpha}(t),  
\end{equation}
where $ \mathcal{M}_{\alpha}(t)= \sum_{n=0}^{\infty} t^{n} P_{\alpha}(n) $ and $P_{\alpha}(n)=\langle n_{\alpha}| \hat{\rho}_{\alpha} | n_{\alpha} \rangle$. While the first factorial moment is simply the sum of the mean number of photons $ M^{(1)}= \frac{d \mathcal{M}(t)  }{d t} |_{t=1} = \langle \hat{N}  \rangle = \sum_{\alpha} M^{(1)}_{\alpha}$, for higher order factorial moments we have non-trivial convolution of the factorial moments of the different optical modes, and this is obviously reflected in the expression of the $g^{(k)}(0)$.

This does not happen when we are dealing with the factorial cumulants. Indeed, according to Eq. (\ref{FCgen}) and Eq. (\ref{MGmm}), we obtain $ \mathcal{F}(t)=  \sum_{\alpha} \log[\mathcal{M}_{\alpha}(t)]=  \sum_{\alpha} \mathcal{F}_{\alpha}(t)$ leading to the interesting consequence that we can write the factorial comulants for all the orders of the multi-mode optical fields as the sum of the factorial cumulants of each single mode (not only for the first order as in the case of the factorial moments), i.e., $ F^{(k)}=\frac{d^{k} \mathcal{F}(t)  }{d t^{k}} |_{t=1}=  \sum_{\alpha} F_{\alpha}^{(k)}$. This leads to the following useful and simple expression for $d^{(k)}$ in the presence of a multimode field: 
\begin{equation} \label{dkmulti}
   d^{(k)}=\sum_{\alpha} z_{\alpha}^k d_{\alpha}^{(k)} 
\end{equation}
being $ d_{\alpha}^{(k)}$ the value of the $k$-th order of the quantifier for the $\alpha$-th mode, and $z_{\alpha}=\langle \hat{n}_{\alpha} \rangle/\langle \hat{N} \rangle$ the relative contribution in terms of the mean number of photons of the $\alpha$-th mode to the multi-mode field.


In the following, we will discuss three examples of applications where the exploitation of $d^{(k)}$ (instead of $g^{(k)}(0)$) provides or is expected to provide a substantial advantage. The first one is the exploitation of $d^{(k)}$ for achieving super-resolved images, the second one for the rejection of Poissonian noise in quantum light sources characterisation, and the third one for the reconstruction of the optical modes in a multimode optical field.   

\textit{QSIPS: Quantum super-resolution imaging with photon statistics.}  Quantum Super-resolution Imaging by Photon Statistics (QSIPS) \cite{Picariello2025} is a photon counting-based super-resolution imaging technique that exploits higher-order factorial cumulants of the photon counting distributions. By measuring  the factorial cumulants, it isolates the $j$-th power of each emitter point-spread function, narrowing it and improving resolution by a factor $\sqrt{j}$  \cite{Picariello2025}. Unlike the classical SOFI technique (exploiting cumulants) which works only in the presence of bright super-Poissonian emitters \cite{Dertinger2009}, and the one exploiting $g^{(k)}(0)$ which works only with single-photon emitters (see e.g.  \cite{Schwartz2013, GattoMonticone2014, Israel2017, Tenne2019}, QSIPS works properly with any kind of non-Poissonian emitters, either sub-Poissonian or super-Poissonian, and at any light level. 

Here we take advantage of the quantifier $d^{(k)}$ to easily explain the working principle of QSIPS. Let us define the probability of detecting a photon of the $\alpha$-th emitter in a specific point in the image plan as $\eta_{\alpha}$. The probabilities $\eta_{\alpha}$ are, in general, different for each emitter accounting for the optical losses, for the detection efficiency (assumed to be reasonably the same on the whole image plane) and for the point spread function of the $\alpha$-th emitter. Thus, the $j$-th power of $\eta_{\alpha}$ ($\eta_{\alpha}^{j}$) corresponds to an effective reduction of the FWHM point spread function of the $\alpha$-th emitter by a factor $\sqrt{j}$ \cite{Picariello2025}.       

Consider the factorial cumulant of the $j$-th order in the chosen position of the image plan $F^{(j)}$. According to Eq. (\ref{dk}), $F^{(j)}= (F^{(1)})^{j} d^{(j)}$ with $F^{(1)}= \langle \hat{N} \rangle $. By substituting Eq. (\ref{dkmulti}) in $F^{(j)}$ and observing that the mean number of photons detected in the chosen point of the image plane emitted by the $\alpha$-th emitter is proportional to $\eta_{\alpha}$ according to $\langle \hat{n}_{\alpha} \rangle = \eta_{\alpha} \langle \hat{n}_{\alpha, true} \rangle$ (being $\langle \hat{n}_{\alpha, true} \rangle$ the mean number of photons emitted by the $\alpha$-th emitter), we obtain that factorial moment of the $j$-th order in the chosen position of the image plan is 
\begin{equation} \label{QSIPS}
    F^{(j)}= \sum_{\alpha} \eta_{\alpha}^{j} \langle \hat{n}_{\alpha, true} \rangle^{j} d_{\alpha}^{(j)}.
\end{equation}

We note that Eq. (\ref{QSIPS}) contains the term of interest $\eta_{\alpha}^{j}$ granting the wanted super-resolution effect mediated by the mean photon number emitted by the source and by the $d_{\alpha}^{(j)}$ of each emitter. We recall that $d_{\alpha}^{(j)}$ is null only in the case of Poissonian sources, while it is non zero in all the other cases ensuring the desired super-resolution effect for both sub- and super-Poissonian emitters.

\textit{Shot-noise rejection in quantum source characterisation.} 
The second-order autocorrelation at zero delay $g^{(2)}(0)$ is the key instrument to assess the sub- or super-Poissonianity of a light source revealing whether photons tend to arrive together (bunching) or separately (antibunching), for example, it is commonly used to assess the quality of single-photon emitters \cite{Eisaman2011, Migdall2013}.

Often these measurements are affected by unwanted Poissonian background counts due to, e.g., pump laser light not completely suppressed, stray light, background photons or detector dark counts. To properly estimate the $g^{(2)}(0)$, rejecting the contribution of this Poissonian noise, it is necessary to develop a dedicated non-trivial statistical model because of the presence of second order factorial moments of the photon counting distribution in the expression of $g^{(2)}(0)$. 
In this perspective, $d^{(2)}$ provides a substantial advantage because it does not require an ad-hoc statistical model. 

Consider the situation in which we have a source $S$ and we want to estimate its statistical emission behavior ($d_{S}^{(2)}$). Together with the signal from the source $S$, there is also an unwanted  Poissonian noise, thus, the mean photon number observed will be $\langle \hat{N} \rangle= \langle \hat{n}_{S} \rangle +\langle \hat{n}_{Bkg} \rangle $, where $\langle \hat{n}_{S} \rangle$ is the mean counted photons emitted by the source, and $\langle \hat{n}_{Bkg} \rangle$ is the mean background counts (i.e. the Poissonian noise). By inverting Eq. (\ref{dkmulti}) and observing that $d_{Bkg}^{(2)}=0$, we see that $d_{S}^{(2)}$ can be evaluated as 
\begin{equation} \label{d2s}
 d_{S}^{(2)}= \frac{\langle \hat{N} \rangle^{2}}{(\langle \hat{N} \rangle-\langle \hat{n}_{Bkg}\rangle)^{2}} d^{(2)}   
\end{equation}
 where $d^{(2)}$ is the experimentally measured value from the factorial cumulants without any correction, $\langle \hat{N} \rangle- \langle \hat{n}_{Bkg} \rangle$ is the mean number of detected counts subtracted from the background counts.     

In End Matters is discussed how to estimate $d^{(2)}$ (and $d^{(3)}$) using a Hanbury Brown and Twiss interferometer (HBT) with single-photon detectors as in the typical setup used to estimate $g^{(2)}$ \cite{Grangier1986} (and $g^{(3)}$).

\textit{Optical mode reconstruction.} Optical mode reconstruction techniques aim at identifying which distinct optical modes are present in a multimode light field and how much each of them contributes to the photon number statistics of the field. 

Ref. \cite{Goldschmidt2013} showed that the higher-order $g^{(k)}(0)$ can reveal the mode structure of multimode light. The values of $g^{(k)}(0)$, which capture the photon-number statistics at successive orders, act as fingerprints of the number of modes, type, and relative intensity. The experiment reconstructed fields with up to three modes even if not perfectly: difficulties arise  when Poissonian light was present together with thermal light and single photons. More recently, Ref. \cite{Knoll2023} presented an extension of the method to noisier mixtures containing also Poissonian light by combining $g^{(k)}(0)$ measured from multiphoton coincidences, with the values of different orders of another quantumness quantifier dubbed $\theta^{(k)}$ \cite{Lachman2016, Moreva2017}, which exploit detector(s) "no-click" events. The added information improved reconstruction fidelity and helped identify single-photon modes even in the presence of a dominant thermal and/or Poissonian background. This was achieved because $\theta^{(k)}$ is insensitive to the Poissonian background (as $d^{(k)}$).
Unfortunately, the values of $\theta^{(k)}$ have the disadvantage of being strongly affected by optical losses, requiring their - often challenging - calibrations.

In contrast, $d^{(k)}$ at different orders appear particularly suitable for mode reconstruction because of their insensitivity to optical losses and Poissonian statistics.
Furthermore, the simple (quasi-linear) expression of quantifiers $d^{(k)}$ in the presence of the multimode optical field - Eq. (\ref{dkmulti}) - makes them even more attractive for the purpose.  
Specifically, to identify the relative modes occupation - given by the unknowns $\{ z_{\alpha} \}$ (with the normalisation condition $\sum_{\alpha} z_{\alpha}=1$) - of an optical field with $M$-modes, it is only necessary to measure the values of $d^{(k)}$ up to the order $(M+1)$. 
Once we have introduced the appropriate values for $\{ d_{\alpha}^{(k)} \}$ according to the hypothesis of the modes that are expected to be present in the multimode optical field, to obtain the unknowns $\{ z_{\alpha} \}$ we simply need to solve the ("quasi-linear") system of equations derived by Eq. (\ref{dkmulti}):  

\begin{equation}
  \begin{cases}
d^{(2)}=\sum_{\alpha} z_{\alpha}^{2} d_{\alpha}^{(2)}  \\
d^{(3)}=\sum_{\alpha} z_{\alpha}^{3} d_{\alpha}^{(3)} \\
 ... \\
d^{(M+1)}=\sum_{\alpha} z_{\alpha}^{M+1} d_{\alpha}^{(M+1)},
\end{cases}  
\end{equation}
by direct inversion or, more likely, using optimisation techniques because of the uncertainties associated to the experimentally measured values $\{ d^{(2)}, d^{(3)}, ..., d^{(M+1)} \}$.

\textit{Concluding Remarks.} 
We introduced the novel quantifiers $d^{(k)}$ that provide some substantial advantages over $g^{(k)}(0)$ without any specific drawbacks. Although the values of both $g^{(k)}(0)$ and $d^{(k)}$ are not affected by optical losses and detection efficiency, only $d^{(k)}$ is not affected by Poissonian noise, which represents a substantial advantage over $g^{(k)}(0)$. To prove the peculiar advantages deriving from the properties of $d^{(k)}$, we discussed three examples of applications. The first application was related to photon-statistics-based super-resolution microscopy. While $g^{(k)}(0)$ can be exploited for achieving super-resolution only in the case of single-photon emitters, the exploitation of $d^{(k)}$ allows achieving super-resolution with emitters exhibiting either sub-Poissonian or super-Poissonian statistics \cite{Picariello2025}. The second one is related to quantification of the properties of quantum emitters in the presence of unwanted background (Poissonian) noise. The third one is related to the expected advantage in the characterisation of the modal structure of complex optical fields thanks to the "quasi-linearity" of the model also for the mode reconstruction.

We expect that, given the advantages shown and the experimental measurement requirements that do not differ from those of $g^{(k)}(0)$, $d^{(k)}$ will become a widely used quantifier when properties of optical fields related to the number of photon distribution have to be assessed. We think that future research directions interesting to explore are the extension of the definition and the use of $d^{(k)}$ to charaterise the correlation of quantum optical fields at different times. Furthermore, we expect that the number of applications that can receive benefits by exploiting $d^{(k)}$ will increase substantially in the future.


\textit{Acknowledgments—} The results presented in this article had also been achieved in the context of the following projects:
QU-TEST which had received funding from the European
Union’s Horizon Europe under the grant agreement number 101113901;
PROMISE which had received funding from the European
Union’s Horizon Europe under grant agreement number 101189611; 
DIREQT, which has received funding from the Chips Joint Undertaking (Chips JU) under grant agreement No [Project Number].


\textit{Data availability—} No datasets were generated or analysed during the current study.


\textit{Conflicts of interest—} The author declares no conflict of interest.

\bibliography{BibliographySGU}

\section*{End Matters}


\textit{Relations between $d^{(k)}$ and $g^{(k)}(0)$.} Here we show how to obtain the relation between $d^{(k)}$ and $g^{(k')}(0)$, specifically we 
show that $d^{(k)}$ can be expressed as a combination of $g^{(k')}(0)$ of different orders with $k' \leq k$.

This can be obtained starting from the definitions of $d^{(k)}$ in Eq. (\ref{dk}) and of
$g^{(k)}(0)=M^{(k)}/(M^{(1)})^{k}$, and exploiting the relation between $\mathcal{F}(t)$ and $\mathcal{M}(t)$ in Eq. (\ref{FCgen}). As examples, we show the case up to $k=4$:
\begin{eqnarray*}
d^{(2)}&=&g^{(2)}(0)-1    \\
d^{(3)}&=&g^{(3)}(0)-3 g^{(2)}(0)+ 2   \\
d^{(4)}&=&g^{(4)}(0) - 4 g^{(3)}(0) - 3(g^{(2)}(0))^{2} +  12 g^{(2)}(0) - 6.
\end{eqnarray*}


\textit{Measuring $d^{(k)}$ with HBT interferometer.} In an HBT interferometer with two threshold single-photon detectors, the measured quantity is the normalised coincidence probability, or anticorrelation parameter $\alpha$ 
expressed as the ratio between the probability of a coincidence in the measurement time gate and the product of the "click" probabilities at the reflected and transmitted outputs of the HBT interferometer \cite{Grangier1986}. In the low-photon-flux regime, detector clicks are proportional to photon counts, so $\alpha$ approximates the zero-delay second-order Glauber autocorrelation function $g^{(2)}$, both in the case of finite temporal gates or pulsed excitation \cite{Grangier1986, Moreva2019, Rebufello2019}.

Background clicks from dark counts or stray light create accidental coincidences, making the measured $ g^{(2)}  (\approx \alpha)$ somehow distorted with respect to the real value of the source under test $S$, leading to the need for developing an appropriate statistical correction model. For example, in the case of measurements with temporal gates affected by the presence of uncorrelated background (Poissonian) noise $g_{S}^{(2)} $ is calculated as $g_{S}^{(2)} =\frac{R_{AB} w^{-1} - R_{A} b_{B}  - R_{B} b_{A}  +  b_{A} b_{B}  }{(R_{A} - b_{A}) (R_{B} - b_{B})  }$, with $R_{AB}$ the measured coincidence rate, $R_{A(B)}$ the measured count rate by detector $A(B)$, $b_{A(B)}$ the measured background count rate by detector $A(B)$ and $w$ the temporal gate \cite{Grangier1986, Rebufello2019}.

In the case of $d^{(2)}_{S}$ the formula simplifies to
\begin{equation}
 d^{(2)}_{S} =\frac{R_{AB} - R_{A} R_{B} w }{(R_{A} - b_{A}) (R_{B} - b_{B}) w },
\end{equation}
containing the measured value of $d^{(2)} = \frac{R_{AB} - R_{A} R_{B} w }{R_{A} R_{B} w }$ corrected by the factor $\frac{1}{z_{S}^{2}} = \frac{R_{A} R_{B} }{(R_{A} - b_{A}) (R_{B} - b_{B})  } $ as in Eq. (\ref{d2s}). 

Analogously, in the case of a pulsed source, we define the probability of a click by detector $A(B)$ as $Q_{A(B)}= q_{A(B)}+ B_{A(B)}$ per excitation pulse, where $q_{A(B)}$ is the probability that the count is due to the signal of the source of interest $S$, while $B_{A(B)}$ is the probability that the count is due to the uncorrelated background. In this case, we have \cite{Moreva2019} $g_{S}^{(2)} (0)=\frac{Q_{AB}  - Q_{A} B_{B}  - Q_{B} B_{A}  +  B_{A} B_{B}  }{(Q_{A} - B_{A}) (Q_{B} - B_{B})  }$ where $Q_{AB}$ is the probability of measuring a coincidence.  

In this case $d^{(2)}_{S}$ is also provided by a simpler formula
\begin{equation}
 d^{(2)}_{S} =\frac{Q_{AB} - Q_{A} Q_{B} }{(Q_{A} - B_{A}) (Q_{B} - B_{B})  },
\end{equation}
containing the measured value of $d^{(2)} = \frac{Q_{AB} - Q_{A} Q_{B}  }{Q_{A} Q_{B}  }$ corrected by the factor $\frac{1}{z_{S}^{2}}$ which, in this case, is the ratio of probabilities $\frac{1}{z_{S}^{2}} = \frac{Q_{A} Q_{B} }{(Q_{A} - B_{A}) (Q_{B} - B_{B})  } $. 

The advantage of $d^{(k)}_{S}$ over  $g^{(k)}_{S} (0)$ becomes even more evident when we are dealing with $k>2$. For example, for k=3 $d^{(3)}_{S}$ is obtained as 
\begin{equation}
 d^{(3)}_{S} =\frac{
Q_{abc}
- Q_{ac}Q_b
- Q_aQ_{bc}
- Q_{ab}Q_c
+ 3Q_aQ_bQ_c
}{
(Q_a-B_a)(Q_b-B_b)(Q_c-B_c)
},
\end{equation}
while $g^{(3)}_{S}(0)$ is
\begin{equation}
\begin{aligned}
g^{(3)}_{S}(0)
&=
\frac{1}{
(Q_a-B_a)(Q_b-B_b)(Q_c-B_c)
}
\\
&\quad\times
\Bigl(
Q_{abc}
-B_b Q_{ac}
+B_a B_c Q_b
\\
&\qquad
-4B_a B_b B_c
+B_b B_c Q_a
-B_c Q_{ab}
\\
&\qquad
-B_a Q_{bc}
+B_a B_b Q_c
\Bigr).
\end{aligned}
\end{equation}

\end{document}